# Assessment of Pre-Service Teachers in Higher Education: Process-Product Evidence Under Generative AI

Sihan Sun and Shurui Bai

Department of Mathematics and Information Technology

The Education University of Hong Kong

Correspondence: sihansun@s.eduhk.hk

**Abstract**

Generative AI can help pre-service teachers (PSTs) produce polished lesson plans without making their planning competence visible. This pilot case study examined whether instructor-scored final lesson plans were corroborated by process evidence in a postgraduate course. All 60 PSTs submitted final plans. We developed an AI agent that scaffolded problem solving and evaluated plans through guidance rather than complete outputs. Agent use was voluntary and generated worksheets, chatlogs, and reflections as process evidence. Four same-topic cases were compared. Process-product-provenance analysis showed that similar or high scores rested on markedly different levels of reasoning and traceability. The findings suggest that PST assessment in GenAI contexts should include compact, accountable process evidence to support defensible scoring and deliberate professional learning.

## 1. Introduction

Generative artificial intelligence (GenAI) challenges a familiar assumption in higher education assessment: that a polished submission adequately represents the capability being judged. Large language models can produce coherent, rubric-responsive assignments, including lesson plans. The concern is therefore not limited to plagiarism or authorship. A valid assessment also needs evidence that supports claims about what students know and can do (Dawson et al., 2024; Kane, 2013).

The Artificial Intelligence Assessment Scale (AIAS) specifies five levels of permitted AI use, from no AI to full AI use, helping educators align assistance with learning outcomes and communicate expectations (Furze et al., 2024; Perkins et al., 2024). This may reduce ambiguity, but permission does not itself provide evidence of learning. When GenAI can produce the assessed artifact, such frameworks may need to be paired with structural changes to the evidence students must provide (Corbin et al., 2025).

This issue is especially consequential in pre-service teacher (PST) education. Research on lesson-planning competence describes planning as a set of connected decisions about content, learners, teaching strategies, sequencing, assessment, and evaluation (Cevikbas et al., 2024). PSTs may struggle to coordinate these decisions and may not identify weak or incorrect GenAI suggestions without careful evaluation (Gurl et al., 2025). A polished plan can therefore conceal weaknesses in the reasoning behind it. If those weaknesses remain unaddressed, they may limit the learning opportunities that PSTs later provide to their own students.

To support learning while making planning decisions more visible, we developed a two-stage AI agent. It scaffolded problem analysis, evaluated alignment in developing lesson plans, and offered individualized revision suggestions without producing a completed solution or plan. The study asked: What patterns of alignment and misalignment emerge among PSTs’ agent-mediated process evidence, provenance records, and instructor-scored final plans when GenAI is accessible?

## 2. Background

### 2.1 Assessment evidence under GenAI

Assessment links observed performance to claims about capability (Kane, 2013; Mislevy et al., 2003). GenAI complicates this link because a final artifact may combine student reasoning, AI-generated content, editing, and other support. The final product remains important, but it is harder to interpret when the decisions and revisions behind it are not observed. Assessment design should therefore make students’ developing capability, critical evaluation, and improvement visible (Bearman & Luckin, 2020; Corbin et al., 2025).

### 2.2 PST lesson planning as professional reasoning

Lesson planning is professional reasoning rather than template completion. It involves interpreting an instructional situation, anticipating learners’ needs, sequencing activities, and aligning them with outcomes and assessment (Cevikbas et al., 2024). A final plan shows artifact quality, but not necessarily how the PST defined the problem, considered alternatives, or revised the design. When GenAI is accessible, product quality and demonstrated planning competence may diverge. Teacher education therefore needs evidence of how key decisions were made and improved.

## 3. Method

### 3.1 Context and AI agent

The study was conducted in a postgraduate teacher-education course titled Coding and Computational Thinking. The 60 enrolled PSTs were asked to design a computational-thinking lesson by first analyzing a problem and then developing an aligned lesson plan. Computational thinking provided the instructional context rather than the theoretical focus of the study. Scratch was used in instructor demonstrations, students could choose from course-provided problems or identify another suitable problem.

Use of the agent was voluntary. In Stage 1, it scaffolded analysis of the problem context, decomposition, pattern recognition, abstraction, and algorithmic thinking. In Stage 2, it evaluated alignment among the emerging ideas, learning objectives, teaching and learning activities, strategies, and assessment, and then offered revision suggestions. The agent was constrained from generating a completed solution or lesson plan. Students submitted a separate final lesson plan, which the course instructor scored using a rubric available to the class. Students could also access external GenAI tools.

### 3.2 Data and focal cases

The dataset comprised saved worksheets, agent interactions, process and final reflections, and instructor scores. We first mapped all 60 final plans against the available process evidence. Fifty-four students used Stage 1 and 17 used Stage 2; all Stage 2 users also had Stage 1 records, producing 17 complete two-stage trails. The main analysis focused on these 17 students. To reduce variation in task suitability, we then compared four focal cases that selected the same course-provided problem topic: designing a smart garbage classification system.

### 3.3 Process-product-provenance analysis

We adapted assessment-validity principles into a process-product-provenance analytic lens (Table 1). Product evidence comprised the submitted final lesson plan and instructor score. Process evidence comprised the task analysis and pedagogical decisions recorded in the two agent stages. Provenance evidence captured traceable links among initial ideas, agent interactions, revisions, reflections, and final decisions.

Two study-specific rubrics were developed to score the stage worksheets. Stage 1 assessed problem suitability and explicit evidence of decomposition, pattern recognition, abstraction, and algorithmic thinking. Stage 2 assessed alignment between each practice and the proposed objectives, activities and strategies, and assessment. Only concrete, internally consistent evidence was credited, on the contrast, generic labels, blanks, and contradictions were not. Provenance was examined through substantive changes and reflections explaining how and why the plan developed. Analysis was descriptive and comparative. A process-product discrepancy indicated insufficient corroboration of a score-to-capability claim, not misconduct.

# 4. Results

## 4.1 Availability and quality of the evidence chain

All 60 students received final lesson plan score assigned by their instructor, ranging from 66 to 97 out of 100. Stage 1 was used by 54 students across 133 recorded dialogue sessions, whereas Stage 2 was used by 17 students across 53 sessions. Thus, only 17 students (28.3%) produced a complete two-stage process trail. For the remaining 43 students (71.7%), the final product score could not be compared with evidence from both agent stages.

Among the 17 students, only six selected problems that clearly required the intended computational thinking practices. In several other cases, students began with a preferred Scratch activity and then attached computational thinking terms retrospectively, resulting in tool-first rather than problem-first designs. Because agent use was voluntary, comparable process evidence was not required for the summative score. Moreover, having a complete two-stage record did not necessarily indicate conceptually strong reasoning.

## 4.2 Same-topic cases

The four focal students addressed the same suitable problem, reducing variation due to topic choice. Their final scores were 72, 82, 82, and 97, but the evidence supporting those scores differed substantially (Table 2).

Case A (72) described an “identify-check-locate” decomposition. However, the descriptions were broad, the algorithm omitted decision conditions, and Stage 2 introduced unrelated game mechanics. The lower product score was broadly consistent with the weak process evidence.

Case B (82) framed decomposition mainly as Scratch functions rather than components of the real-world problem. The proposed patterns were not derived from the subproblems, and functional and structural patterns were conflated. The process record therefore provided only partial support for the final plan.

Case C (82) identified relevant variables and classification steps, but Stage 2 expanded them into standardized objectives and repeated activities. The final product was plausible, yet the record did not show clearly how specific analytical decisions shaped its pedagogical structure.

Case D (97) had a short process trail. The final reflection stated that the agent’s suggestions were not consistently helpful and that substantial independent thinking was required, but it did not identify the decisions or revisions through which the plan improved. The score may reflect genuine capability, but the available process and provenance evidence did not adequately corroborate it.

Across the four cases, product quality and documented process quality were not consistently ordered. Similar scores were supported by different levels of conceptual evidence, and the highest-scoring plan showed the largest gap between the product and the available process trail.

## 5. Discussion

The findings are consistent with the view that assessment validity is a more useful starting point than cheating detection (Dawson et al., 2024). The data do not establish improper GenAI use. Instead, they show an evidentiary problem: final lesson plans received scores even when the available observations offered limited support for interpreting those scores as evidence of planning competence. The process-product-provenance lens made the gap among product quality, documented reasoning, and traceability visible.

Uneven agent uptake also has a practical implication. Participation declined sharply from Stage 1 problem analysis to Stage 2 plan evaluation. If process evidence is to support PST learning and score interpretation, it may need to become a required but compact assessment component. This need not involve grading interaction counts. A manageable evidence bundle could include one problem analysis checkpoint, one evaluated revision, and a brief explanation of why major AI suggestions were accepted, modified, or rejected.

The tool-first pattern requires cautious interpretation. Some PSTs appeared to select Scratch first and attach computational thinking terms later, suggesting surface alignment rather than problem-driven reasoning. However, Scratch was used in instructor demonstrations, which may have cued students to treat the tool as the starting point. A stronger design would require PSTs to justify the instructional problem before selecting technology and show how final-plan elements follow from earlier analysis. The agent could then flag weak links and prompt reconsideration rather than improve wording.

Process-product discrepancies could also be used diagnostically. A high-scoring plan with limited process evidence should not be penalized automatically. Instead, it could trigger a brief verification task in which the PST defends a decision, reconstructs a revision, or responds to a counterexample. Conversely, a weaker final product supported by coherent reasoning may indicate a need for help with representation rather than conceptual understanding. Used in this way, process evidence can guide targeted support while preserving the lesson plan as an authentic professional product.

Assessing PST assignments in contexts where GenAI is available may have features of a wicked problem. AI capabilities, educational expectations, staff workload, fairness, and acceptable assistance continue to change, so no detector, prohibition, or single assessment format is likely to resolve every tension (Corbin et al., 2026). The proposed lens is not a universal solution. It is a locally adaptable way to ask whether claims based on final products are supported by proportionate evidence of professional reasoning.

The next phase should test this approach with larger and more varied cohorts. Required process checkpoints would allow comparisons across assessment conditions or agent functions. Interviews could distinguish undocumented independent reasoning from externally generated development. Independent coding, regression, and cross-case comparison could then examine whether process and provenance indicators explain score differences and identify recurring forms of misalignment.

## 6. Conclusion

Most final lesson plan scores in this pilot could not be compared with a complete two-stage process trail. Among the four same-problem cases, similar or high scores were supported by different levels of reasoning and traceability. These findings do not demonstrate AI misuse. They suggest that final-product scores alone may be insufficient for judging planning competence when GenAI is accessible.

The process-product-provenance lens points to a practical response: retain the final lesson plan, but pair it with compact evidence of problem analysis, evaluated revision, and decision rationale. This combination may help teacher educators interpret scores more defensibly, identify surface alignment, and support more deliberate AI-assisted planning. Future research should test whether required checkpoints and brief verification tasks improve both the validity and formative value of PST assessment across courses and agent designs.

**Table 1**
*Operationalization of process-product-provenance evidence*

| Evidence source | Operational meaning | Analytic role |
| --- | --- | --- |
| Product | Submitted final lesson plan and instructor-assigned score | Shows the quality of the assessed professional artifact |
| Process | Problem analysis and pedagogical decisions recorded across the two agent stages | Provides evidence of the planning competence behind the final product |
| Provenance | Traceable links among initial ideas, agent interactions, revisions, reflections, and final decisions | Shows how process decisions and revisions connect to the final product |

**Table 2**
*Comparison of four same-topic focal cases*

| Case | Final score | Process evidence | Provenance evidence | Interpretation |
| --- | --- | --- | --- | --- |
| A | 72 | Broad decomposition; incomplete algorithm; cross-task inconsistencies | Some records, but weak conceptual continuity | Lower score broadly corroborated |
| B | 82 | Scratch-function framing; patterns not derived from subproblems | Limited links from analysis to final alignment | Product stronger than documented reasoning |
| C | 82 | Relevant variables and classification steps; standardized Stage 2 expansion | Moderate traceability; specific transitions unclear | Partially corroborated |
| D | 97 | Short process trail; limited documented development | Reflection asserted independent thinking but did not specify revisions | Largest product-process gap; not evidence of misconduct |